\documentclass[11pt]{article}

\usepackage[margin=1.2in]{geometry}
\usepackage[T1]{fontenc}
\usepackage{lmodern}
\usepackage{microtype}
\usepackage{setspace}
\usepackage{longtable}
\usepackage{booktabs}

\usepackage{titlesec}
\titleformat{\section}{\normalfont\normalsize\bfseries}{\thesection}{0.7em}{}
\titleformat{\subsection}{\normalfont\normalsize\bfseries}{\thesubsection}{0.7em}{}
\titleformat{\subsubsection}{\normalfont\normalsize\itshape}{\thesubsubsection}{0.7em}{}
\titlespacing*{\section}{0pt}{1.2em}{0.5em}
\titlespacing*{\subsection}{0pt}{0.9em}{0.3em}
\titlespacing*{\subsubsection}{0pt}{0.7em}{0.2em}

\usepackage{amsmath,amssymb,amsfonts}
\usepackage{graphicx}
\usepackage{booktabs}
\usepackage{caption}
\usepackage{subcaption}
\usepackage{authblk} 

\usepackage[numbers,square,sort&compress]{natbib}
\usepackage[hidelinks]{hyperref}

\title{Reconstructing turbulent momentum transport in pipe flow from exact coherent states
}

\author[1]{W. Hu}
\author[2]{J. Buzhardt}
\author[1]{C. R. Constante-Amores\thanks{crconsta@illinois.edu}}

\affil[1]{Department of Mechanical Science and Engineering,
University of Illinois Urbana-Champaign}

\affil[2]{Department of Chemical and Biological Engineering,
University of Wisconsin-Madison}

\date{}

\begin{document}
\maketitle

\begin{abstract}
Turbulent flows exhibit high-dimensional chaotic dynamics, yet their motion is thought to be organized by simple, unstable invariant solutions of the Navier-Stokes equations. 
Whether this hypothesized dynamical organization can reproduce the statistical properties of wall-bounded turbulence, such as momentum transport and frictional drag, remains unclear. 
Establishing such a connection would provide a quantitative link between the macroscopic statistics of turbulence and a finite collection of simple dynamical structures, while also offering the possibility of a more compact and interpretable description of turbulent behavior.
Here, we investigate turbulent pipe flow at $Re=2500$, restricted to a shift-and-reflect symmetry subspace, using an expanded library of 52 relative periodic orbits (RPOs). 
Weighted averages over these orbits reproduce the Reynolds-stress profiles from direct numerical simulation with a combined relative error of 4.1\%, 
and recover the mean wall friction to within 1.6\%; comparable accuracy is obtained with uniform weighting. 
This agreement is achieved despite limited state-space coverage: only $39.9\%$ of sampled turbulent states lie within a prescribed distance of the RPOs.  We further identify finite-time intervals during which turbulent trajectories shadow individual RPOs. 
These results demonstrate quantitative reconstruction of
momentum transport and frictional drag 
from a finite library of RPOs in three-dimensional wall-bounded turbulence.
\end{abstract}

\section{Introduction}

The dynamical systems view of turbulence, rooted in the seminal work of Hopf \citep{Hopf_1948}, describes turbulent motion as a chaotic trajectory evolving in a high-dimensional state space organized by simple, unstable invariant solutions of the Navier--Stokes equations, known as exact coherent states (ECS), and their stable and unstable manifolds \citep{Gibson_2008,Kawahara_arfm,Graham_ecs,budanur_jfm_2017,Ashtari}. Within this framework, the statistical properties of turbulence may, in principle, be reconstructed from the collective contributions of these simple invariant solutions \citep{cvitanovic1995dynamical,Christiansen1997}. Despite substantial progress in identifying ECS and establishing their dynamical relevance, their ability to quantitatively reproduce turbulent momentum-transport statistics in three-dimensional (3D) wall-bounded flows remains largely unexplored.

Early studies identified periodic orbits in plane Couette flow~\cite{KAWAHARA_KIDA_2001} and nonlinear travelling waves in pipe flow~\cite{Faisst_Eckhardt,wedin_kerswell_2004}, the latter subsequently observed experimentally~\cite{Hof_2004}.
Subsequent studies extended this picture through the discovery of relative periodic orbits (RPOs) in both plane Couette and pipe flows~\cite{Viswanath_2007,willis_avila_2013,Willis_2016}. 
Beyond identifying these solutions, analyses of their state-space geometry and invariant manifolds have provided evidence that ECS organize turbulent trajectories~\cite{Gibson_2008,willis_avila_2013,budanur_jfm_2017}. 
In particular, \citet{budanur_jfm_2017} demonstrated finite-time shadowing of individual RPOs by turbulent pipe-flow trajectories, supporting their proposed role as organizing structures.

\begin{figure}[!t]
\centering
\includegraphics[width=0.9\linewidth]{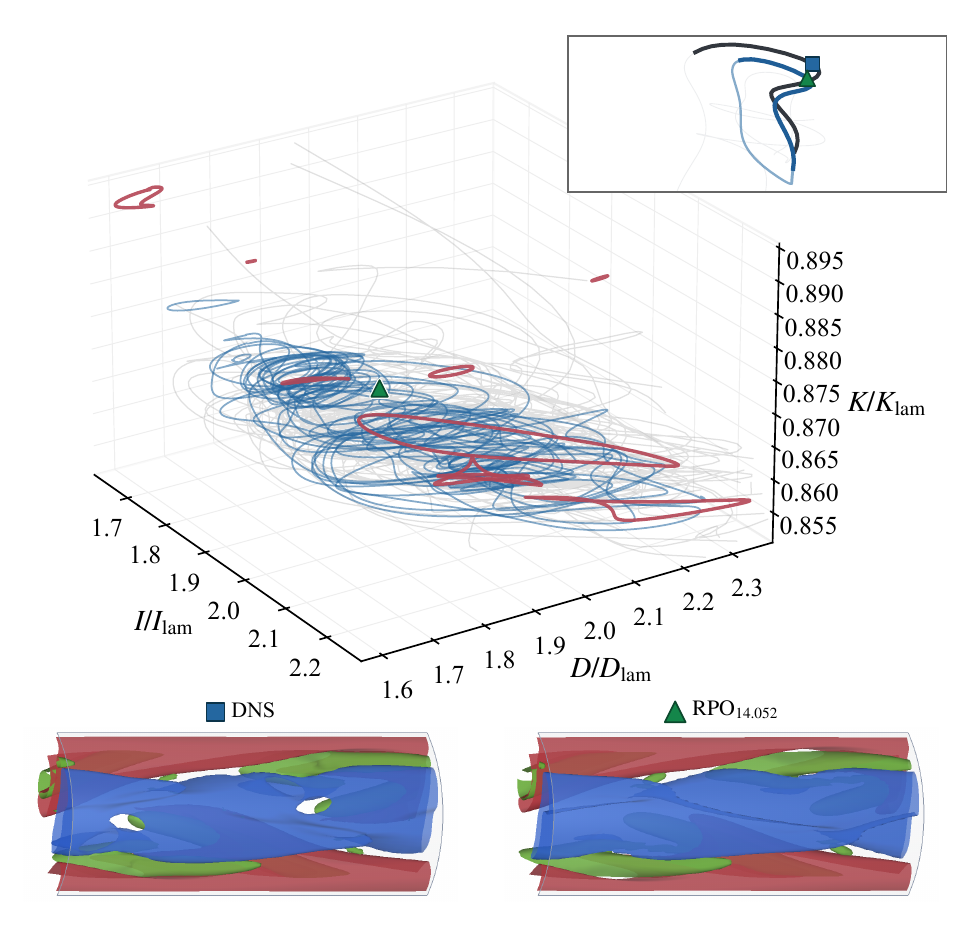}
\caption{
Projection of turbulent pipe flow and its invariant solutions 
onto the ($\mathit{I}$-$\mathit{D}$-$\mathit{K}$)  space.
Previously identified RPOs are shown as blue curves, newly identified RPOs in red, and DNS in gray.
The inset highlights a shadowing event, with corresponding DNS (square)
and RPO (triangle) states. Lower panels show their instantaneous flow structures, with isosurfaces of $u_z'=\pm0.15$ (blue/red)
and $\lambda_2=-1.6$ (green).
}
\label{fig:state_space}
\end{figure}

Beyond organizing turbulent trajectories, ECS may also provide a basis for reconstructing turbulent statistics.
An early demonstration was provided by \citet{KAWAHARA_KIDA_2001}, who showed that a single periodic orbit closely reproduced the mean velocity and velocity-fluctuation statistics of turbulent plane Couette flow.
\citet{schneider2007statistical} subsequently quantified the contributions of coherent flow structures to Reynolds stresses in transitional pipe flow by classifying their occurrence and transitions.
Studies of the Kuramoto–Sivashinsky equation established foundations for describing chaotic dynamics and reconstructing statistical averages using periodic orbits \citep{Christiansen1997,LanCvitanovic2008,CvitanovicDavidchackSiminos}.
In two-dimensional Kolmogorov flow, \citet{chandler_kerswell_2013} reconstructed energy and dissipation distributions from recurrent solutions, while \citet{Page_2024} later recovered probability distributions of energy production and dissipation, as well as mean velocity and velocity-fluctuation statistics, using weighted averages over a library of periodic orbits. In 3D Kolmogorov flow, \citet{Yalniz} developed a periodic-orbit-based Markov representation that reproduced long-time averages of flow observables.
\citet{wang2025mathematically} further demonstrated statistical reconstruction from periodic orbits in a low-dimensional chaotic regime of Taylor–Couette flow, providing another example in a 3D wall-bounded flow.

Previous studies have established that turbulent trajectories can shadow individual ECS over finite intervals, providing direct evidence of their dynamical relevance \citep{budanur_jfm_2017,Krygier,Suri2020,crowley2022turbulence}. 
Together with the statistical reconstructions discussed above, these results highlight the relevance of ECS to both the dynamics and statistical properties of turbulent flows. 
However, it remains unclear whether accurate reconstruction of turbulent momentum-transport statistics requires extensive state-space coverage or can be achieved with a comparatively small collection of ECS providing only limited coverage. 
Here, we quantify both geometric proximity and statistical reconstruction accuracy within a common framework for 3D wall-bounded turbulence.

In this work, we investigate whether a finite collection of ECS can quantitatively reconstruct Reynolds-stress profiles and associated momentum transport in 3D wall-bounded turbulence. 
We expand existing libraries of ECS in turbulent pipe flow, quantify their proximity to turbulent trajectories, and identify episodes of finite-time shadowing. 
Weighted averages over the RPOs reproduce the radial Reynolds-stress profiles, with comparable results obtained using Markov and uniform weights.
The reconstructed Reynolds shear stress and mean pressure input determine the mean velocity profile through the axial momentum balance. The Markov-weighted orbit-averaged inputs reproduce the mean wall friction with a relative error of 1.6\%. These results demonstrate that accurate statistical reconstruction does not require close geometric correspondence between most turbulent states and the available invariant solutions.

\section{Framework}

We consider incompressible Newtonian flow through a circular pipe at constant mass flux and Reynolds
number $Re=U_b\text{D}/\nu=2500$, where $U_b$ is the bulk velocity, $D$ the pipe diameter and $\nu$ the
kinematic viscosity. We use $\text{D}$, $U_b$, and $\text{D}/U_b$ as the characteristic scales for length, velocity,
and time, respectively, so that the pipe wall is at $r=1/2$.
Direct numerical simulations (DNS) are performed using OpenPipeFlow \citep{willis2017openpipeflow}, with Fourier discretization in the axial and azimuthal directions and a Chebyshev grid in the radial direction.
Following \citep{Willis_2016,budanur_jfm_2017,pipe_flow}, we consider a minimal-flow-unit domain with axial period $L=\pi/\alpha$ ($\alpha=1.7$, fundamental axial wavenumber $k_z=2\alpha$), fourfold azimuthal periodicity $m_p=4$, and shift-and-reflect symmetry.

We construct a library of 52 RPOs by supplementing 43 previously identified solutions~\citep{budanur_jfm_2017,pipe_flow} with nine newly computed RPOs.
An RPO satisfies
$\mathbf{u}(T)=g_z(\ell)\mathbf{u}(0)$,
where $T$ is its period and $g_z(\ell)$ denotes a streamwise translation by $\ell$.
In searching for additional RPOs, we target regions of state space that are frequently visited by the turbulent trajectory but poorly represented by the existing library.
We employ an RPO search using a Newton-Krylov solver~\citep{willis2017openpipeflow} based on initial guesses generated from dynamic mode decomposition~\cite{page_kerswell_2020}. 
Figure~\ref{fig:state_space} shows
the 52 RPOs projected onto the 3D space spanned by the kinetic energy $\mathcal{K}$, viscous dissipation rate $\mathcal{D}$, and power input $\mathcal{I}$, each normalized by its laminar value.
The gray curve shows a DNS trajectory of over 1250 time units, which provides the reference statistics used throughout this work.
Further details of the search procedure and RPO library are provided in the Supplemental Material (SM).

We quantify the proximity of the turbulent trajectories to individual RPOs using the normalized state-space distance
\begin{equation}
d_k(t)\triangleq
\min_{\tau,\ell}
\frac{
\left\|
\boldsymbol{u}_{\mathrm{DNS}}(t)
-g_z(\ell)\boldsymbol{u}_k(\tau)
\right\|_{L^2}
}{
\Sigma_{\mathrm{DNS}}
}.
\label{eq:rpo_distance}
\end{equation}
Here, 
$\|\cdot\|_{L^2}$ denotes the volume-averaged $L^2$ norm, 
and the minimization is performed over the temporal phase $\tau$ of the $k$th RPO and all streamwise translations $\ell$. 
Distances are normalized by $\Sigma_{\mathrm{DNS}}$, the time-averaged distance of DNS states from their temporal mean.
The minimum distance to the library of $N$ RPOs is $ d(t)\triangleq\min_{k}d_k(t)$.
This quantity measures the instantaneous proximity of the DNS trajectory to the RPO library and identifies the nearest RPO at each snapshot.

We distinguish instantaneous proximity from shadowing, 
which additionally requires that the DNS trajectory and an RPO evolve together over a finite time interval.
A turbulent trajectory is classified as shadowing the $k$th RPO over an interval of length $T_\mathcal{I}$ when three conditions are simultaneously satisfied: (i) the same RPO remains the nearest member of the library throughout the interval, with $d_k(t)\leq d_c$, where the distance threshold $d_c=0.4$ is adopted following previous work \citep{Krygier}; 
(ii) the matched temporal phase progresses approximately at unit rate with respect to DNS time;
and (iii) the encounter persists for at least one characteristic escape time, $T_{\mathcal{I}}\geq t_{\mathrm{esc},k}$,
where $t_{\mathrm{esc},k}\triangleq\gamma_k^{-1}$ and
$\gamma_k$ denotes the sum of the real parts of all unstable Floquet exponents of the $k$th RPO.
These criteria distinguish sustained, temporally coherent encounters from isolated close approaches. For further details and justification for these criteria, see the SM.

\begin{figure*}
\centering
\includegraphics[width=\linewidth]{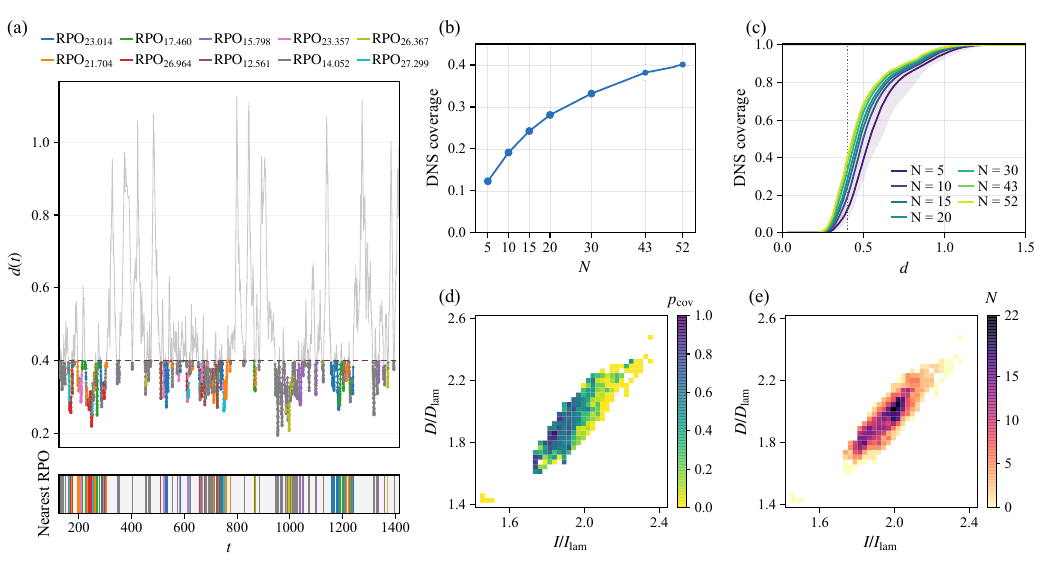}
\caption{
(a) DNS–RPO distance $d(t)$ (top) and nearest-RPO identity (bottom), highlighting close approaches to the ten most frequently matched RPOs. (b) DNS coverage versus RPO library size at $d_c=0.4$ and (c) versus distance threshold $d$. (d) Local coverage fraction, $p_{\mathrm{cov}}$, and (e) number of distinct RPOs in the $(\mathcal{I},\mathcal{D})$ projection at $d_c=0.4$. 
}
\label{fig:coverage}
\end{figure*}

Assigning each DNS snapshot to its nearest RPO defines a discrete sequence from which we estimate the transition probabilities $P_{ij}=N_{ij}/\sum_k N_{ik}$. The Markov weights $\mathbf{w}^P$ are then given by the stationary distribution of the resulting Markov chain, $(\boldsymbol{w}^{P})^{T}\boldsymbol{P}=(\boldsymbol{w}^{P})^{T}$.
To account for the incomplete coverage of the DNS trajectory, we also consider an augmented Markov chain in which snapshots satisfying $d(t)>d_c$ are assigned to an additional (NULL) state.
The NULL-conditional weights are obtained by conditioning the stationary distribution of the augmented chain on the event that the chain is not in the NULL state (see SM).

\section{Results}

We first examine the extent to which the RPO library represents the turbulent trajectory in state space.
The minimum distance $d(t)$ between the DNS trajectory and the RPO library reveals intermittent close approaches to individual RPOs (figure 2a), with encounters involving the ten most frequently matched RPOs highlighted in color.
We define DNS coverage as the fraction of DNS snapshots satisfying $d(t)\leq d_c$, which is 39.9\% for the complete library of 52 RPOs. 
Median DNS coverage over randomly selected subsets increases with library size, but with diminishing returns (figure~\ref{fig:coverage}b); expanding the library from 43 to 52 RPOs increases coverage from 38.2\% to 39.9\%. 
This trend persists across a range of distance thresholds (figure~\ref{fig:coverage}c). 
To examine how coverage varies  across the $(I,D)$ plane, we compute the local coverage  fraction $p_{\mathrm{cov}}$, defined as the fraction of DNS  snapshots in each bin satisfying $d(t)\leq d_c$ (figure~\ref{fig:coverage}d). 
Figure~\ref{fig:coverage}e shows the number of distinct RPOs matched to these snapshots.
The lower-input and lower-dissipation region is comparatively well populated by RPOs, while turbulent excursions towards higher input and dissipation remain poorly represented. 
Whether such nonuniform coverage is sufficient for accurate reconstruction of turbulent momentum transport is not evident a priori.

\begin{figure*}
\centering
\includegraphics[width=\linewidth]{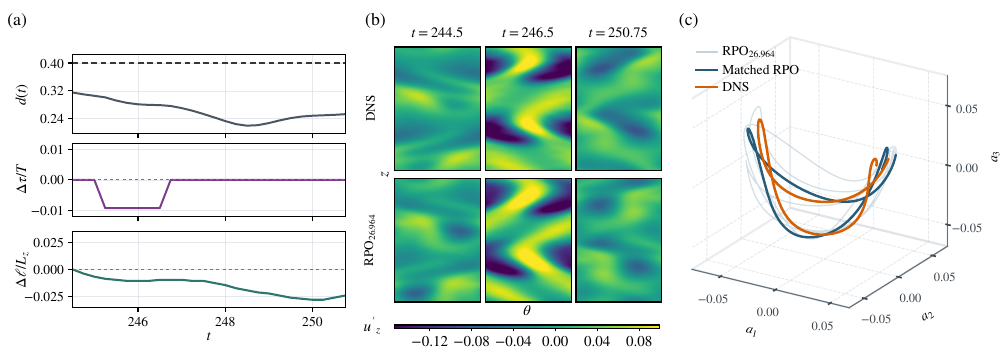}
\caption{
(a) Minimum distance $d(t)$, temporal-phase and axial-shift mismatches.
(b) Streamwise velocity fluctuations $u'_z$ in the $z$–$\theta$ plane ($r/R\approx0.285$) from DNS (top) and phase-matched RPO (bottom).
(c) Projections onto the first three principal components $(a_1,a_2,a_3)$, showing the complete RPO (gray), the matched RPO segment (blue), and the turbulent trajectory (orange) over the shadowing interval.}
\label{fig:shadowing}
\end{figure*}

Having quantified the coverage of turbulent state space, we next examine whether proximity to an RPO corresponds to shadowing. 
Approximately 10\% of the turbulent trajectory satisfies all three shadowing criteria, corresponding to roughly one-quarter of the time spent within the RPO neighborhoods.
Figure~\ref{fig:shadowing} shows a representative event involving $\text{RPO}_{26.964}$. The DNS
remains within the prescribed distance threshold throughout the interval, with a
mean distance of $0.262$. 
The matched RPO phase advances nearly synchronously with the DNS ($d\tau/dt=1.029$, $R^2=0.998$), while the temporal-phase and axial-shift mismatches remain below $0.0093T$ and $0.0283L_z$, respectively (see figure~\ref{fig:shadowing}a). The encounter lasts $T_{\mathcal{I}}=6.25$,
corresponding to approximately $1.22\,t_{\mathrm{esc}}$.
Figure~\ref{fig:shadowing}b compares instantaneous DNS and RPO velocity fields in the $z$–$\theta$ plane ($r/R\approx0.285$).
The matched orbit captures the spatial arrangement and temporal evolution of the streamwise velocity fluctuations throughout the encounter. Their close evolution is further illustrated in figure~\ref{fig:shadowing}c, where the DNS trajectory follows the RPO in a projection onto the leading principal components. Agreement is therefore not limited to instantaneous proximity but extends to the finite-time evolution of the flow. Additional representative events are presented in the SM.

\begin{figure*}
\centering
\includegraphics[width=\linewidth]{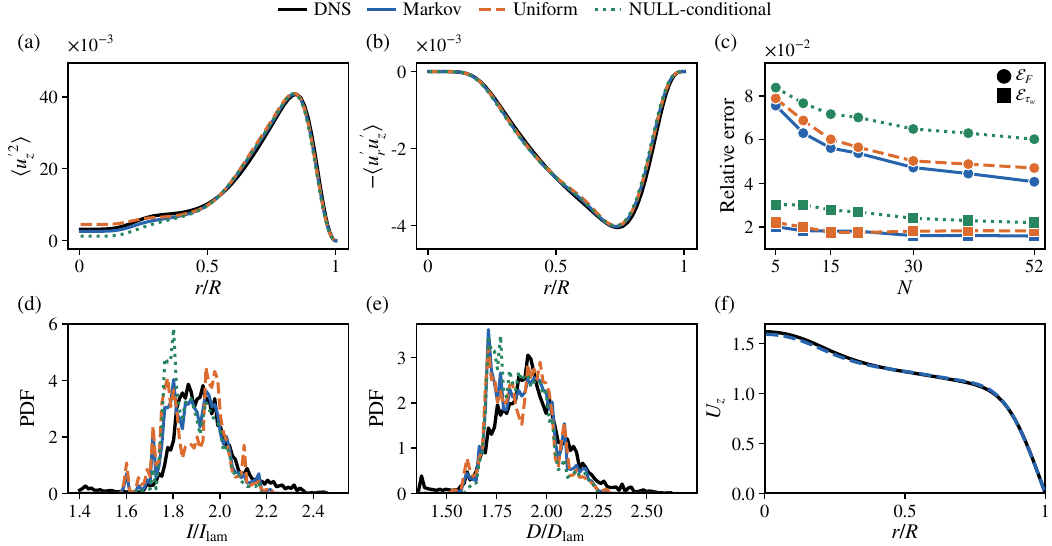}
\caption{
Statistical reconstruction of turbulent pipe flow from RPOs. (a-b) Radial profiles of $\langle u_z^{'2}\rangle$ and $-\langle u_r'u_z'\rangle$. (c) Relative errors in the reconstructed   Reynolds stresses ($\mathcal{E}_F$)   and  mean wall shear stress ($\mathcal{E}_{\tau_w}$) versus RPO library size $N$. (d-e) PDFs of  power input $I/I_{lam}$, and dissipation $D/D_{lam}$. (f) Mean axial velocity  profile.}
\label{fig:statistics}
\end{figure*}

We now examine whether a finite library of RPOs can reproduce the statistical properties of turbulent pipe flow. Writing $U_i^{\mathrm{RPO}}(r)=\sum_{k=1}^{N}w_k\langle u_i\rangle_k(r)$ for the reconstructed mean velocity, the Reynolds stresses are reconstructed 
as
\begin{equation} R_{ij}^{\mathrm{RPO}}(r) = \sum_{k=1}^{N}w_k\langle u_i u_j\rangle_k(r) - U_i^{\mathrm{RPO}}(r)U_j^{\mathrm{RPO}}(r), \end{equation}
where $w_k$ is 
the statistical weight of the $k$th RPO.
We consider three weighting schemes: uniform weighting ($w_k^U=1/N$), Markov weighting, and NULL-conditional weighting.
Comparing uniform and Markov weighting allows us to assess the importance of accounting for the relative occupation frequencies of the RPO states, while comparing the two Markov weighting schemes allows us to assess the effect of assigning DNS snapshots with $d(t)>d_c$ to their nearest RPOs.

The RPO ensemble closely reproduces all four Reynolds-stress profiles, including the shear stress governing turbulent momentum transport 
(figure~\ref{fig:statistics}a,b show $\langle u_z^{\prime 2}\rangle$ and $\langle u_r'u_z'\rangle$).
The reconstructed Reynolds shear stress  determines the  wall friction through the integrated axial momentum balance, 
\[
\begin{aligned}
\tau_w &
=\frac{8\overline I}{Re}\,, \quad
\overline I =
1+4Re\int_0^{1/2} r^2\langle u_r'u_z'\rangle\,dr,
\end{aligned}
\]
where 
\(\overline I\) is the mean power input normalized by its laminar value.

We quantify the reconstruction accuracy of the Reynolds stresses using the relative error $\mathcal{E}_F(N)= \|\mathbf{R}^{(N)}-\mathbf{R}^{\mathrm{DNS}}\|_F/
\|\mathbf{R}^{\mathrm{DNS}}\|_F$,
where $R_{ij}(r)=\langle u_i'u_j'\rangle$, and that of the mean wall friction using the relative error
$\mathcal{E}_{\tau_w}(N)=
|\overline{\tau}_w^{(N)}-\overline{\tau}_w^{\mathrm{DNS}}|/
|\overline{\tau}_w^{\mathrm{DNS}}|$.
The norm $\|\cdot\|_F$ denotes the $L^2$ norm of the pointwise Frobenius norm over the pipe radius.
Even a library of five RPOs recovers the Reynolds stresses and mean wall friction with errors below $9\%$ and $3.1\%$, respectively (see figure~\ref{fig:statistics}c). Increasing the library to 52 RPOs more than triples the geometric coverage, yet yields comparatively modest improvements in the transport statistics. The Reynolds-stress error decreases to $4.1\%$, $4.7\%$, and $6.0\%$  and the corresponding wall-friction errors to $1.6\%$, $1.8\%$, and $2.2\%$, for Markov, uniform, and NULL-conditional weighting, respectively (figure~\ref{fig:statistics}c).
This comparable accuracy is achieved despite substantial differences between the Markov and uniform weights ($\|\boldsymbol{w}^{P}-\boldsymbol{w}^{U}\|_1=0.669$). The weak sensitivity of wall friction is consistent with the small dispersion in orbit-averaged dissipation ($6.1\%$ relative standard deviation), since $\overline{I}_k=\overline{D}_k$ for each RPO. The Markov-weighted ensemble also recovers the mean axial velocity profile with a relative error of $0.88\%$ (figure~\ref{fig:statistics}f). 

In contrast to the Reynolds-stress profiles, the probability distributions of kinetic energy, power input, and dissipation are only partially recovered (figure~\ref{fig:statistics}d-e;  see SM for kinetic energy). All three weighting schemes underrepresent the tails of these distributions, consistent with the scarcity of RPOs associated with excursions away from the core of the turbulent attractor.
Nevertheless, the reconstructed mean axial velocity profile is in excellent agreement with DNS (figure~\ref{fig:statistics}f), consistent with the accurate recovery of the Reynolds shear stress and the mean momentum balance (see SM). These results suggest that an accurate reconstruction of mean momentum transport does not require resolving the full range of turbulent fluctuations.

\section{Conclusions}

We have shown that a finite collection of unstable relative periodic orbits quantitatively reproduces turbulent momentum transport and frictional drag in a minimal pipe flow. Despite covering only approximately 40\% of the turbulent trajectory, the RPO library reconstructs the Reynolds stresses and mean wall friction with errors of approximately 4\% and 2\%, respectively. This accuracy is remarkably insensitive to the choice of statistical weights and persists even though the distributions of kinetic energy, power input, and dissipation are only partially recovered.
These findings suggest that an accurate representation of turbulent transport does not require extensive geometric coverage of the turbulent attractor or a detailed reconstruction of its invariant measure. Searches for invariant solutions could therefore prioritize their contributions to momentum transport rather than geometric coverage alone. Whether this picture holds at higher Reynolds numbers and in spatially extended turbulent flows remains an open question.\\

\noindent \emph{Acknowledgments.} 
We thank Ashley P. Willis and Nazmi Burak Budanur  for sharing their libraries of ECS.

\bibliographystyle{apsrev4-2}
\bibliography{Main}

\clearpage

\setcounter{figure}{0}
\renewcommand{\theHfigure}{supp.\arabic{figure}}
\captionsetup[figure]{name=Supplemental Figure}
\captionsetup[table]{name=Supplemental Table}

\begin{center}
\textbf{\large Supplemental Material:}\\[0.3cm]
\textbf{\large Reconstructing turbulent momentum transport in pipe flow
from exact coherent states}\\
\end{center}

This Supplemental Material includes the following:

\begin{itemize}

\item \textbf{SECTION 1.} A description of the data set and library of RPOs

\item \textbf{SECTION 2.} Search for additional RPOs and library of RPOs

\item \textbf{SECTION 3} Calculation of characteristic escape times 

\item \textbf{SECTION 4.} Coverage and shadowing criteria

\item \textbf{SECTION 5.} Markov transition model

\item \textbf{SECTION 6.} Mean axial momentum balance and wall friction

\end{itemize}

\clearpage

\section*{\textbf{SECTION 1}}

We perform DNS of an incompressible viscous fluid moving inside of a pipe with a circular cross-section. We consider flow with a constant mass flux. The dimensionless forms of the Navier-Stokes equations are expressed as

\begin{equation*}
\frac{\partial \boldsymbol{v}}{\partial t}+
\boldsymbol{U} \cdot\nabla \boldsymbol{v} + 
\boldsymbol{v} \cdot\nabla \boldsymbol{U} +
\boldsymbol{v} \cdot\nabla \boldsymbol{v} 
= -\nabla p
+ 32 \frac{\beta}{Re} \boldsymbol{e}_z
+\frac{1}{Re} \nabla^2 \boldsymbol{v},
\end{equation*}
\begin{equation}\label{div}
 \nabla \cdot \boldsymbol{v}=0.
\end{equation}
The equations are solved in cylindrical coordinates 
$(r,\theta, z)$ which refer to the radial, azimuthal and the streamwise (axial) directions, respectively. 
Here, $\boldsymbol{v}$ and $p$ stand for the perturbation velocity and the periodic pressure, respectively.  
The Reynolds number $Re$ is defined as $Re=U_bD/\nu=2500$, where $U_b$, $D$ and $\nu$ are the bulk velocity, the pipe diameter and the kinematic viscosity, respectively.
Lengths and velocities are made non-dimensional using ${D}$ and $U_b$ as characteristic values, and hence, time is nondimensionalized using ${D}/U_b$. The velocity $\boldsymbol{v}=(v_r, v_\theta,v_z)$ represents the deviation from laminar Hagen-Poiseuille flow equilibrium $\textbf{U}(r)=2 (1-(2r)^2)\boldsymbol{e}_z$. To maintain constant mass flux, a pressure gradient is required, and the excess pressure needed is measured by the feedback variable $\beta = \beta (\boldsymbol{v})$; thus the total dimensionless pressure gradient is $(1 + \beta)(32/Re)$, and $\beta=0$ for laminar flow.

To perform the DNS of the incompressible turbulent pipe flow, we use the pseudo-spectral code OpenPipeFlow \citep{willis2017openpipeflow}. 
Fourier discretization is used for the periodic axial ($z$) and azimuthal ($\theta$) directions, with $K$ and $M$ representing the number of Fourier modes, i.e.,
\begin{equation}
\label{openpipe_eq}
\left \{ \boldsymbol{v} \right \} (r,\theta,z,t) = \sum_{m=-(M-1)}^{M-1} \sum_{k=-(K-1)}^{K-1} \boldsymbol{B}_{mk}(r,t) e^{im_pm\theta}e^{2ik\alpha z}.
\end{equation}
Here, $\boldsymbol{B}_{mk}(r,t)$
represents a three-vector of Fourier amplitudes, $m_p$ is a parameter to control the azimuthal periodicity, and $\alpha=\pi/L$ is a parameter that controls the length of the pipe; the fundamental axial wavenumber is $k_z=2\alpha$. In the radial direction, a Chebyshev grid clusters points near the wall to resolve velocity gradients.
No-slip and no-penetration boundary conditions are enforced at the wall.
For a more detailed description of the numerical method, we refer to \citet{willis2017openpipeflow}.

In pipe flow the cylindrical wall restricts the rotation symmetry to rotation about the $z$-axis and restricts translational movement along it. 
Let ${g}(\phi, \ell)$ represent the shift operator, where $g(\phi, 0)$ signifies an azimuthal rotation by $\phi$ about the pipe axis, and $g(0, \ell)$ indicates the streamwise translation by $\ell$. Let $\sigma$ represent the reflection about the $\theta = 0$ azimuthal angle. Thus

\begin{equation*}
\left.\begin{matrix}
{g}(\phi, \ell)[u_r, u_\theta,u_z,p](r,\theta,z) = [u_r, u_\theta,u_z,p](r,\theta-\phi,z-\ell)
\\ 
\sigma[u_r, u_\theta,u_z,p](r,\theta,z) = [u_r, -u_\theta,u_z,p](r,-\theta,z)
\end{matrix}\right\}
\label{continuos_sym}
\end{equation*}

The symmetry group of streamwise periodic pipe flow is $SO(2)_z \times O(2)_{\theta}$.
In this paper, we restrict the dynamics  to the `shift-and-reflect' symmetry subspace

\begin{equation}
S = \{e, \sigma  {g}_{z}(L/2) \},
\end{equation}
where ${g}_{z}(L/2)$ represents a streamwise shift by $L/2$, i.e., flow fields satisfying
\begin{equation}
[u_r, u_\theta,u_z,p](r,\theta,z)=[u_r, -u_\theta,u_z,p](r,-\theta,z-L/2).
\label{eq_SR}
\end{equation}
This requirement couples the streamwise translations with the azimuthal reflection.

In this work, we construct models for a minimal flow unit for pipe flow at $Re=2500$, with $m_p=4$ and $\alpha=1.7$, as in previous studies \citep{Willis_2016,budanur_jfm_2017,pipe_flow}. 
The computational domain is given by 
\begin{equation}
\Omega=
[0,1/2]\times[0,2\pi/m_p]\times [0,\pi/\alpha]
\end{equation}
Thus, the domain size in wall units for the wall-normal, azimuthal, and streamwise dimensions is
 $\Omega^+ \approx [100,160,370]$, respectively, which compares well with the minimal flow units for Couette flow and plane Poiseuille flow (i.e., $\Omega^+ \sim[68,128,190]$ and $\Omega^+  \approx [>40,100,250-300]$, respectively).

Data were generated with $\delta t=0.0025$ on a grid $(N_r,M,K)=(64,10,14)$ (as in previous studies \citep{Willis_2016,budanur_jfm_2017,pipe_flow}). At this resolution, $(\Delta\theta D/2)^+ \approx 5.3$ and $\Delta z^+ \approx 8.8$ (which is consistent with grid sizes used by \citet{jimenez_1991}). The resolution was tested to ensure mesh-independent results, confirmed by a drop in the energy spectra by at least four orders of magnitude.

The DNS trajectory comprises 5,666 snapshots sampled at intervals of $\Delta t=0.25$. After discarding the first 500 snapshots to eliminate initial transients, the remaining 5,166 snapshots, spanning $125.25\leq t\leq1416.5$, are used to quantify state-space coverage and construct the Markov transition matrix.

\subsection*{State-space organisation of the turbulent dynamics}

To visualise the organisation of the turbulent dynamics around the recurrent solutions, we project the turbulent trajectory onto the three-dimensional space spanned by the kinetic energy $K$, the energy-input rate $\mathcal{I}$ and the viscous-dissipation rate $\mathcal{D}$. The kinetic energy is computed from the total velocity $\boldsymbol{u}=\boldsymbol{U}+\boldsymbol{v}$ as

\begin{equation}
    K=\frac{1}{\mathcal V}\int_0^L\int_0^{2\pi/m_p}\int_0^{1/2}\frac12\boldsymbol u\cdot\boldsymbol u\,r\,dr\,d\theta\,dz
\end{equation}

The power input required to maintain constant mass flux and dissipation due to viscosity are defined as
\begin{equation}
I=\frac{32}{Re}(1+\beta),
\end{equation}


\begin{equation}
D=\frac{1}{Re\,\mathcal V}\int_0^L\int_0^{2\pi/m_p}\int_0^{1/2}|\nabla\times\boldsymbol u|^2\,r\,dr\,d\theta\,dz.
\end{equation}
Here, $\mathcal V=\pi L/(4m_p)$ is the domain volume. The quantities plotted in the state-space projections are $ K=K/K_{\rm lam}$, $ I=I/I_{\rm lam}$, and $ D=D/D_{\rm lam}$, where $K_{\rm lam}=2/3$ and $I_{\rm lam}=D_{\rm lam}=32/Re$ are the corresponding laminar values.
The turbulent trajectory is concentrated within a compact core of the $({K},{I},{D})$ projection, but intermittently enters a low-activity region characterised by reduced ${I}$ and ${D}$.

\begin{figure}
\begin{center}
\includegraphics[width=0.9\linewidth]{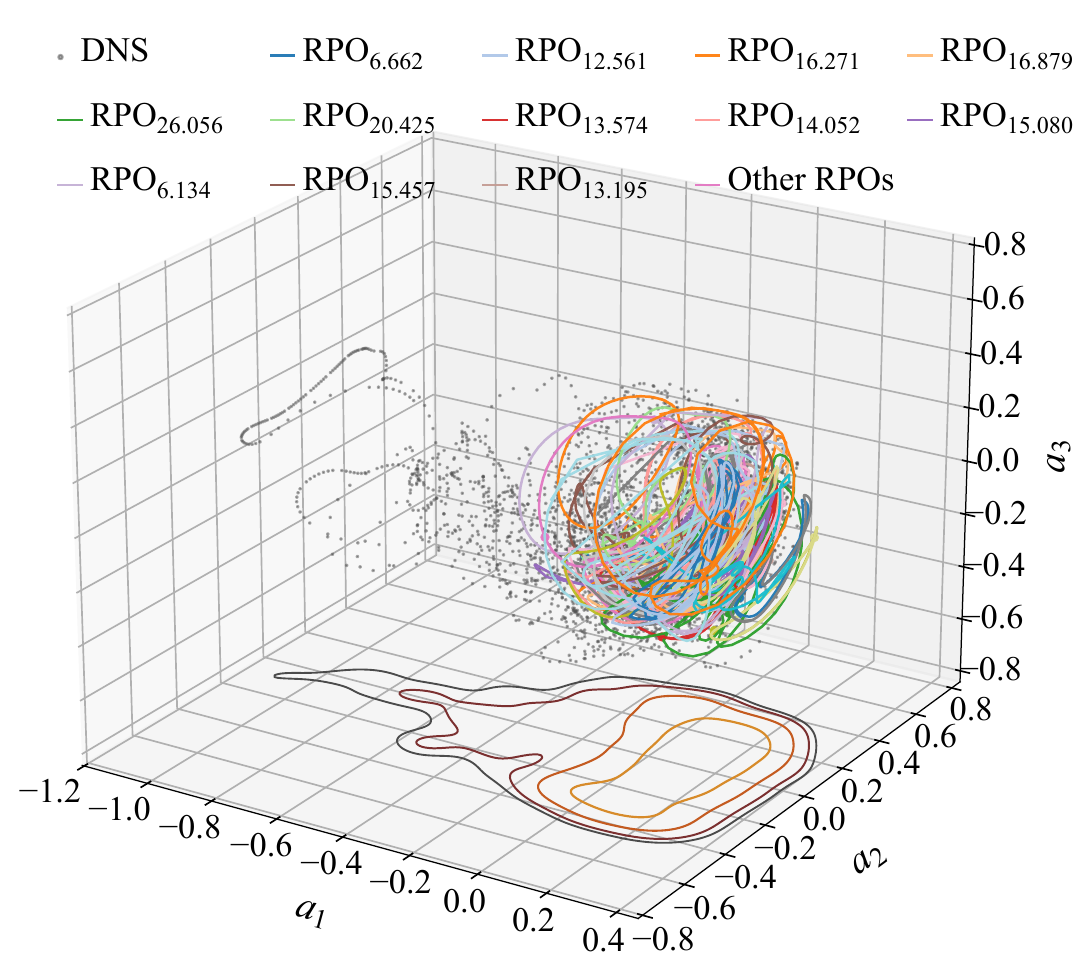}\\
\end{center}
\caption{
Symmetry-reduced state-space projections of the turbulent trajectory and relative periodic orbits.
Projection onto the first three principal components of the
symmetry-reduced turbulent data. 
}
\label{fig:state_space1}
\end{figure}

To visualize the turbulent trajectory and the RPOs in a common three-dimensional state-space projection, we perform principal component analysis (PCA) on a collection of $N$ states  $\hat{\boldsymbol{p}}_i$ in the symmetry-reduced state space (following \citet{Budanur_Hof_2017,Budanur_prf}).  The data are centered by subtracting the ensemble mean 
$\bar{\boldsymbol{p}}$, such that 
$\tilde{\boldsymbol{p}}_i = \hat{\boldsymbol{p}}_i 
- \bar{\boldsymbol{p}}$. We construct the correlation matrix
\begin{equation}
    M_{ij} = \frac{1}{N-1}
    \langle \tilde{\boldsymbol{p}}_i,
    \tilde{\boldsymbol{p}}_j \rangle_{L^2},
\end{equation}
and compute its singular value decomposition, $M = USV^T$.  An orthonormal basis is then constructed from the linear combinations 
of the mean-subtracted states,
\begin{equation}
    \boldsymbol{e}_j = 
    \sum_{i=1}^{N} U_{ij}\tilde{\boldsymbol{p}}_i,
    \qquad
    \hat{\boldsymbol{e}}_j =
    \frac{\boldsymbol{e}_j}{\|\boldsymbol{e}_j\|_{L^2}}.
\end{equation}
The resulting modes are ranked according to their contribution to  the total variance of the data, with $S_{jj}$ denoting the variance 
captured by the $j$th mode. The state-space coordinates are obtained  by projecting the instantaneous mean-subtracted state onto these modes,
\begin{equation}
    a_j(t) = \langle \tilde{\boldsymbol{p}}(t),
    \hat{\boldsymbol{e}}_j \rangle_{L^2}.
\end{equation}
Retaining the leading principal components allows us to visualize  the dynamics in a low-dimensional state-space projection.

Supplemental Figure~\ref{fig:state_space1} shows the projection of the turbulent trajectory and recurrent ECS onto the leading principal components $(a_1,a_2,a_3)$.  The available RPOs are concentrated within the most densely populated region of the turbulent distribution. However, overlap in these low-dimensional projections does not establish proximity in the full state space. We therefore quantify DNS--RPO proximity using the full velocity field in Section~4.

\section*{\textbf{SECTION 2}}

Although DNS trajectories approach several of the available solutions from \citet{Willis_2016,budanur_jfm_2017} and \citet{pipe_flow},
substantial portions of the turbulent state space remain poorly represented. This motivates a targeted search for additional ECS in regions where the distance between DNS states and the existing RPO library is relatively large. We distinguish between two types of regions, those that are frequently visited by turbulence but remain poorly covered by known RPOs, and less frequently visited excursions that lie particularly far from the existing solutions. The former are of particular interest because they contribute repeatedly to the turbulent dynamics, whereas the latter may contain invariant solutions associated with excursions away from the more frequently visited regions of state space. We apply a dynamic mode decomposition (DMD) procedure to segments of the turbulent trajectory that are poorly represented by the available RPOs. The dominant oscillatory
components identified by DMD provide estimates of the recurrence periods and initial conditions. These candidate solutions are subsequently refined using a Newton–Krylov method until the relative residual falls below a prescribed tolerance of $\mathcal{O}(10^{-4})$ (following previous work \cite{willis_avila_2013}). Supplemental Table \ref{tab:TW_solutions} provides a complete list of the ECS considered in this study.

\begingroup
\small
\centering

\begin{longtable}{lrrcrrrl}
\caption{Complete library of ECS at $Re=2500$. We report the RPO period $T$, mean dissipation $\bar D$, mean downstream velocity $\bar c$, dimension of the unstable manifold $d_U$, real part of the leading stability eigenvalue or Floquet exponent $\mu^{\max}$, and characteristic escape time $t_{\mathrm{esc}}$. The final column indicates the source of each solution. Previously reported solutions and those found in this work are listed separately.}
\label{tab:TW_solutions}\\

\hline
Solution & $T$ & $\bar D$ & $\bar c$ & $d_U$ & $\mu^{\max}$ & $t_{\mathrm{esc}}$ & Source \\
\hline
\endfirsthead

\hline
Solution & $T$ & $\bar D$ & $\bar c$ & $d_U$ & $\mu^{\max}$ & $t_{\mathrm{esc}}$ & Source \\
\hline
\endhead

\hline
\endfoot

\hline
\endlastfoot

\multicolumn{8}{l}{\textit{Previously reported RPOs}}\\
\hline

$\mathrm{RPO}_{4.908}^{(1)}$ & 4.907750 & 2.0324 & 1.089629 & 7 & 0.14421 & 2.5080 & \citet{pipe_flow} \\
$\mathrm{RPO}_{4.908}^{(2)}$ & 4.907750 & 2.0172 & 1.089653 & 7 & 0.14421 & 2.5080 & \citet{pipe_flow} \\
$\mathrm{RPO}_{4.954}$ & 4.954305 & 2.015 & 1.089884 & 3 & 0.14477 & 2.5289 & \citet{Willis_2016} \\
$\mathrm{RPO}_{6.134}$ & 6.134404 & 1.86 & 1.090526 & 9 & 0.18051 & 1.9177 & \citet{budanur_jfm_2017} \\
$\mathrm{RPO}_{6.239}$ & 6.239000 & 1.8644 & 1.086897 & 6 & 0.15138 & 2.1940 & \citet{pipe_flow} \\
$\mathrm{RPO}_{6.662}$ & 6.662488 & 1.805 & 1.124202 & 3 & 0.05354 & 6.4554 & \citet{budanur_jfm_2017} \\
$\mathrm{RPO}_{6.668}$ & 6.668201 & 1.805 & 1.124440 & 3 & 0.05357 & 6.4526 & \citet{Willis_2016} \\
$\mathrm{RPO}_{7.269}$ & 7.269242 & 2.015 & 1.103947 & 6 & 0.18153 & 1.7753 & \citet{budanur_jfm_2017} \\
$\mathrm{RPO}_{7.272}$ & 7.272351 & 2.015 & 1.104379 & 6 & 0.17946 & 1.7515 & \citet{budanur_jfm_2017} \\
$\mathrm{RPO}_{7.424}$ & 7.424107 & 1.838 & 1.112811 & 6 & 0.11385 & 2.3008 & \citet{Willis_2016} \\
$\mathrm{RPO}_{7.718}$ & 7.717944 & 1.707 & 1.141496 & 5 & 0.09846 & 3.3071 & \citet{Willis_2016} \\
$\mathrm{RPO}_{8.761}$ & 8.760500 & 1.7582 & 1.147127 & 8 & 0.18342 & 1.3565 & \citet{pipe_flow} \\
$\mathrm{RPO}_{9.039}$ & 9.039250 & 1.7503 & 1.124378 & 7 & 0.13861 & 1.2384 & \citet{pipe_flow} \\
$\mathrm{RPO}_{9.664}$ & 9.663500 & 2.0475 & 1.088261 & 7 & 0.17998 & 2.4615 & \citet{pipe_flow} \\
$\mathrm{RPO}_{9.735}$ & 9.734582 & 2.05 & 1.088200 & 7 & 0.18418 & 2.4342 & \citet{Willis_2016} \\
$\mathrm{RPO}_{11.696}$ & 11.695987 & 1.961 & 1.111016 & 9 & 0.10258 & 2.4063 & \citet{budanur_jfm_2017} \\
$\mathrm{RPO}_{12.026}$ & 12.025918 & 2.09 & 1.089942 & 8 & 0.14722 & 1.7308 & \citet{budanur_jfm_2017} \\
$\mathrm{RPO}_{12.561}$ & 12.560852 & 2.053 & 1.085234 & 9 & 0.16440 & 2.1164 & \citet{budanur_jfm_2017} \\
$\mathrm{RPO}_{13.195}$ & 13.194560 & 1.839 & 1.119092 & 5 & 0.06286 & 4.5826 & \citet{Willis_2016} \\
$\mathrm{RPO}_{13.574}$ & 13.574166 & 1.987 & 1.101462 & 7 & 0.11911 & 1.8987 & \citet{budanur_jfm_2017} \\
$\mathrm{RPO}_{14.052}$ & 14.052149 & 1.903 & 1.109734 & 7 & 0.13589 & 2.0406 & \citet{Willis_2016} \\
$\mathrm{RPO}_{15.080}$ & 15.079820 & 2.06 & 1.084761 & 8 & 0.15088 & 1.5156 & \citet{budanur_jfm_2017} \\
$\mathrm{RPO}_{15.457}$ & 15.456542 & 1.781 & 1.148205 & 5 & 0.12110 & 2.7861 & \citet{Willis_2016} \\
$\mathrm{RPO}_{15.798}$ & 15.797988 & 1.869 & 1.126053 & 6 & 0.10945 & 1.9844 & \citet{budanur_jfm_2017} \\
$\mathrm{RPO}_{16.271}$ & 16.270535 & 1.978 & 1.088939 & 7 & 0.14669 & 1.6954 & \citet{budanur_jfm_2017} \\
$\mathrm{RPO}_{16.879}$ & 16.879465 & 1.969 & 1.099556 & 6 & 0.12415 & 2.0590 & \citet{budanur_jfm_2017} \\
$\mathrm{RPO}_{17.210}$ & 17.209736 & 1.999 & 1.099941 & 9 & 0.14199 & 2.1316 & \citet{budanur_jfm_2017} \\
$\mathrm{RPO}_{17.460}$ & 17.459722 & 1.917 & 1.122429 & 6 & 0.08955 & 2.1177 & \citet{Willis_2016} \\
$\mathrm{RPO}_{20.425}$ & 20.425497 & 1.809 & 1.129628 & 5 & 0.08074 & 4.6001 & \citet{Willis_2016} \\
$\mathrm{RPO}_{21.704}$ & 21.703657 & 1.868 & 1.120840 & 7 & 0.10897 & 2.7724 & \citet{budanur_jfm_2017} \\
$\mathrm{RPO}_{22.063}$ & 22.062652 & 2.032 & 1.102837 & 7 & 0.13217 & 2.0612 & \citet{budanur_jfm_2017} \\
$\mathrm{RPO}_{22.087}$ & 22.087000 & 1.7985 & 1.106246 & 6 & 0.16159 & 1.7767 & \citet{pipe_flow} \\
$\mathrm{RPO}_{23.014}$ & 23.014363 & 1.874 & 1.121437 & 8 & 0.18708 & 2.0332 & \citet{budanur_jfm_2017} \\
$\mathrm{RPO}_{23.357}$ & 23.357065 & 1.98 & 1.115125 & 6 & 0.09231 & 2.4038 & \citet{Willis_2016} \\
$\mathrm{RPO}_{23.723}$ & 23.722750 & 1.9147 & 1.097317 & 7 & 0.12045 & 1.9854 & \citet{pipe_flow} \\
$\mathrm{RPO}_{24.565}$ & 24.564750 & 2.0036 & 1.097633 & 9 & 0.11971 & 1.5284 & \citet{pipe_flow} \\
$\mathrm{RPO}_{25.671}$ & 25.670750 & 1.9793 & 1.098985 & 7 & 0.11955 & 3.1452 & \citet{pipe_flow} \\
$\mathrm{RPO}_{25.975}$ & 25.974750 & 1.9036 & 1.115225 & 7 & 0.04353 & 6.5123 & \citet{pipe_flow} \\
$\mathrm{RPO}_{26.056}$ & 26.056010 & 2.028 & 1.098049 & 7 & 0.14531 & 2.0681 & \citet{budanur_jfm_2017} \\
$\mathrm{RPO}_{26.367}$ & 26.366500 & 1.8270 & 1.108580 & 6 & 0.06616 & 5.5000 & \citet{pipe_flow} \\
$\mathrm{RPO}_{26.964}$ & 26.964146 & 1.826 & 1.125233 & 5 & 0.06010 & 5.1176 & \citet{budanur_jfm_2017} \\
$\mathrm{RPO}_{27.299}$ & 27.298512 & 1.815 & 1.125236 & 4 & 0.05139 & 6.3815 & \citet{Willis_2016} \\
$\mathrm{RPO}_{33.968}$ & 33.968393 & 1.806 & 1.127447 & 4 & 0.05928 & 5.3649 & \citet{budanur_jfm_2017} \\


\hline
\multicolumn{8}{l}{\textit{RPOs found in this work}}\\
\hline

$\mathrm{RPO}_{1.862}$ & 1.861885 & 2.143131 & 0.915388 & 19 & 0.45398 & 0.3463 & This work \\
$\mathrm{RPO}_{3.346}$ & 3.345934 & 1.983605 & 1.122911 & 14 & 0.59457 & 0.3103 & This work \\
$\mathrm{RPO}_{4.331}$ & 4.330964 & 1.762643 & 1.050723 & 9 & 0.22894 & 1.2727 & This work \\
$\mathrm{RPO}_{6.148}$ & 6.148323 & 2.182785 & 1.063976 & 8 & 0.22666 & 1.3339 & This work \\
$\mathrm{RPO}_{7.406}$ & 7.406159 & 1.834511 & 1.112514 & 6 & 0.11105 & 2.3230 & This work \\
$\mathrm{RPO}_{7.469}$ & 7.468904 & 2.052218 & 1.085663 & 7 & 0.12403 & 2.3007 & This work \\
$\mathrm{RPO}_{7.599}$ & 7.598840 & 2.030406 & 1.096171 & 5 & 0.11569 & 2.5041 & This work \\
$\mathrm{RPO}_{11.155}$ & 11.154511 & 2.021794 & 1.107235 & 7 & 0.12957 & 2.5940 & This work \\
$\mathrm{RPO}_{14.383}$ & 14.383006 & 1.645583 & 1.066822 & 8 & 0.18599 & 1.4756 & This work \\


\hline
\multicolumn{8}{l}{\textit{Previously reported TWs}}\\
\hline

$\mathrm{TW}1$ & -- & 1.845 & 1.002396 & -- & -- & -- & \citet{Willis_2016} \\
$\mathrm{TW}2$ & -- & 1.783 & 1.125476 & -- & -- & -- & \citet{Willis_2016} \\
$\mathrm{TW}3$ & -- & 1.968 & 1.155553 & -- & -- & -- & \citet{Willis_2016} \\
$\mathrm{TW}4$ & -- & 2.041 & 1.097488 & -- & -- & -- & \citet{Willis_2016} \\
$\mathrm{TW}5$ & -- & 1.38 & 1.237977 & -- & -- & -- & \citet{Willis_2016} \\
$\mathrm{TW}6$ & -- & 3.279 & 1.051117 & -- & -- & -- & \citet{Willis_2016} \\
$\mathrm{TW}7$ & -- & 1.885 & 1.071181 & -- & -- & -- & \citet{Willis_2016} \\
$\mathrm{TW}8$ & -- & 1.578 & 1.107382 & -- & -- & -- & \citet{Willis_2016} \\
$\mathrm{TW}9$ & -- & 2.039 & 1.091109 & -- & -- & -- & \citet{Willis_2016} \\
$\mathrm{TW}10$ & -- & 1.926 & 1.095942 & -- & -- & -- & \citet{Willis_2016} \\
$\mathrm{TW}11$ & -- & 1.5759 & 1.122842 & -- & 0.49039 & -- & \citet{pipe_flow} \\
$\mathrm{TW}12$ & -- & 1.3325 & 1.350971 & -- & 0.16226 & -- & \citet{pipe_flow} \\
$\mathrm{TW}13$ & -- & 1.4740 & 1.121503 & -- & -- & -- & \citet{pipe_flow} \\
$\mathrm{TW}14$ & -- & 1.4484 & 1.152495 & -- & 0.19570 & -- & \citet{pipe_flow} \\
$\mathrm{TW}15$ & -- & 1.7985 & 1.129529 & -- & 0.35212 & -- & \citet{pipe_flow} \\


\hline
\multicolumn{8}{l}{\textit{TWs found in this work}}\\
\hline

$\mathrm{TW}16$ & -- & 2.035998 & 1.091626 & -- & -- & -- & This work \\
$\mathrm{TW}17$ & -- & 1.744434 & 1.036081 & -- & -- & -- & This work \\
$\mathrm{TW}18$ & -- & 1.580751 & 1.122598 & -- & -- & -- & This work \\
$\mathrm{TW}19$ & -- & 1.644169 & 1.175251 & -- & -- & -- & This work \\
$\mathrm{TW}20$ & -- & 1.663849 & 1.231702 & -- & -- & -- & This work \\
$\mathrm{TW}21$ & -- & 1.738659 & 1.083987 & -- & -- & -- & This work \\
$\mathrm{TW}22$ & -- & 1.532801 & 1.208606 & -- & -- & -- & This work \\
$\mathrm{TW}23$ & -- & 1.524010 & 1.079694 & -- & -- & -- & This work \\
$\mathrm{TW}24$ & -- & 1.324441 & 1.335181 & -- & -- & -- & This work \\

\end{longtable}
\endgroup

Although the library includes 24 travelling waves, we restrict the statistical reconstruction to RPOs, as these capture the temporal evolution of flow structures in addition to their spatial organisation.

\section*{\textbf{SECTION 3.}}

For each RPO, the Floquet multipliers $\Lambda_{p,k}$ are obtained
from the linearised one-period return map with the streamwise
shift removed. The corresponding Floquet exponents are
\begin{equation}
    \lambda_{p,k}
    =
    \frac{1}{T_p}\log \Lambda_{p,k},
\end{equation}
where $T_p$ is the period of RPO $p$. We define the total
unstable expansion rate as
\begin{equation}
    \gamma_p
    =
    \sum_{\Re(\lambda_{p,k})>0}
    m_{p,k}\Re(\lambda_{p,k}),
    \label{eq:gamma_appendix}
\end{equation}
where $m_{p,k}=1$ for a real unstable multiplier and $m_{p,k}=2$
when the stored eigenvalue represents one member of a complex-conjugate pair. 

The characteristic escape time of RPO $p$ is defined as
\begin{equation}
    t_{\mathrm{esc},p}=\gamma_p^{-1}.
\end{equation}

For a DNS--RPO tracking interval of duration
$T_{\mathcal{I}}$, we define the number of
characteristic escape times spanned by the interval as
\begin{equation}
    N_{\mathrm{esc},p}
    =
    \frac{T_{\mathcal{I}}}{t_{\mathrm{esc},p}}
    =
    \gamma_p T_{\mathcal{I}}.
    \label{eq:Nesc}
\end{equation}

As two representative examples, for  $\mathrm{RPO}_{26.964}$ and $\mathrm{RPO}_{14.052}$, the tracking intervals are $244.5\leq t\leq250.75$ and $950\leq t\leq957.5$, respectively, spanning approximately $1.22$ and $3.68$ characteristic escape times ($T_{\mathcal{I}}=6.25$ and $7.5$).

\section*{\textbf{SECTION 4}}

In this section, we present the criteria used to quantify state-space proximity, assess turbulent-state coverage by the RPO library, and identify shadowing events between DNS trajectories and individual RPOs.

\subsection*{Coverage and minimum distance}

Let $\boldsymbol{u}_{\mathrm{DNS}}(t)$ denote the total velocity
field of the DNS at time $t$, and let $\boldsymbol{u}_k(\tau)$
denote the velocity field along the $k$th RPO at temporal
phase $\tau\in[0,T_k)$, where $T_k$ is its period.
To evaluate the distance defined in the main text, we first
introduce the streamwise-aligned distance between a DNS state
and a state along the $k$th RPO,
\begin{equation}
d_k(t,\tau)
\triangleq
\min_{\ell\in[0,L)}
\frac{
\left\|
\boldsymbol{u}_{\mathrm{DNS}}(t)
-
g_z(\ell)\boldsymbol{u}_k(\tau)
\right\|_{L^2}
}{
\Sigma_{\mathrm{DNS}}
}.
\label{eq:pairwise_distance}
\end{equation}
Here, $g_z(\ell)$ denotes a streamwise translation by a
distance $\ell$, whose action on the Fourier coefficients
is given by
\begin{equation}
g_z(\ell)\widehat{\boldsymbol{u}}_{qm}(r)
=
\exp\left(-\frac{2\pi\mathrm{i}q\ell}{L}\right)
\widehat{\boldsymbol{u}}_{qm}(r),
\label{eq:streamwise_group_action}
\end{equation}
where $q$ and $m$ are the streamwise and azimuthal Fourier
mode indices, respectively. The volume-averaged $L^2$ norm
is evaluated over the entire computational domain $\Omega$
using the cylindrical volume element,
\begin{equation}
\|\boldsymbol{a}\|_{L^2}^{2}
=
\frac{1}{V}
\int_{\Omega}
\boldsymbol{a}\cdot\boldsymbol{a}
\,r\,\mathrm{d}r\,\mathrm{d}\theta\,\mathrm{d}z,
\end{equation}
where $V$ is the volume of the computational domain.

The normalization factor $\Sigma_{\mathrm{DNS}}$ is defined
as the time-averaged distance of the DNS states from their
temporal mean,
\begin{equation}
\Sigma_{\mathrm{DNS}}
=
\frac{1}{N_{\mathrm{ref}}}
\sum_{n=1}^{N_{\mathrm{ref}}}
\left\|
\boldsymbol{u}_{\mathrm{DNS}}(t_n)
-
\overline{\boldsymbol{u}}_{\mathrm{DNS}}
\right\|_{L^2},
\label{eq:dns_radius}
\end{equation}
where
\begin{equation}
\overline{\boldsymbol{u}}_{\mathrm{DNS}}
=
\frac{1}{N_{\mathrm{ref}}}
\sum_{n=1}^{N_{\mathrm{ref}}}
\boldsymbol{u}_{\mathrm{DNS}}(t_n).
\label{eq:dns_mean_state}
\end{equation}
Here, $N_{\mathrm{ref}}$ is the number of DNS snapshots.
The same normalization factor is used throughout the study.

Minimization over the temporal phase of the $k$th RPO
then yields the distance introduced in the main text,
\begin{equation}
d_k(t)
\triangleq
\min_{\tau\in[0,T_k)}
d_k(t,\tau),
\qquad
\tau_k^*(t)
\in
\operatorname*{arg\,min}_{\tau\in[0,T_k)}
d_k(t,\tau),
\label{eq:nearest_rpo_phase}
\end{equation}
where $\tau_k^*(t)$ denotes the temporal phase at which
the DNS state is closest to the $k$th RPO.

Finally, the minimum distance to the library of $N$ RPOs
is
\begin{equation}
d(t)
\triangleq
\min_{1\leq k\leq N}d_k(t).
\label{eq:nearest_library_distance}
\end{equation}
All distances are evaluated in the full state space,
with streamwise translation symmetry accounted for
through explicit minimization over $\ell$.
The symmetry-reduced PCA projection is used exclusively
for visualization and does not enter the distance
calculations.

\begin{figure}
\centering
\includegraphics[width=\linewidth]{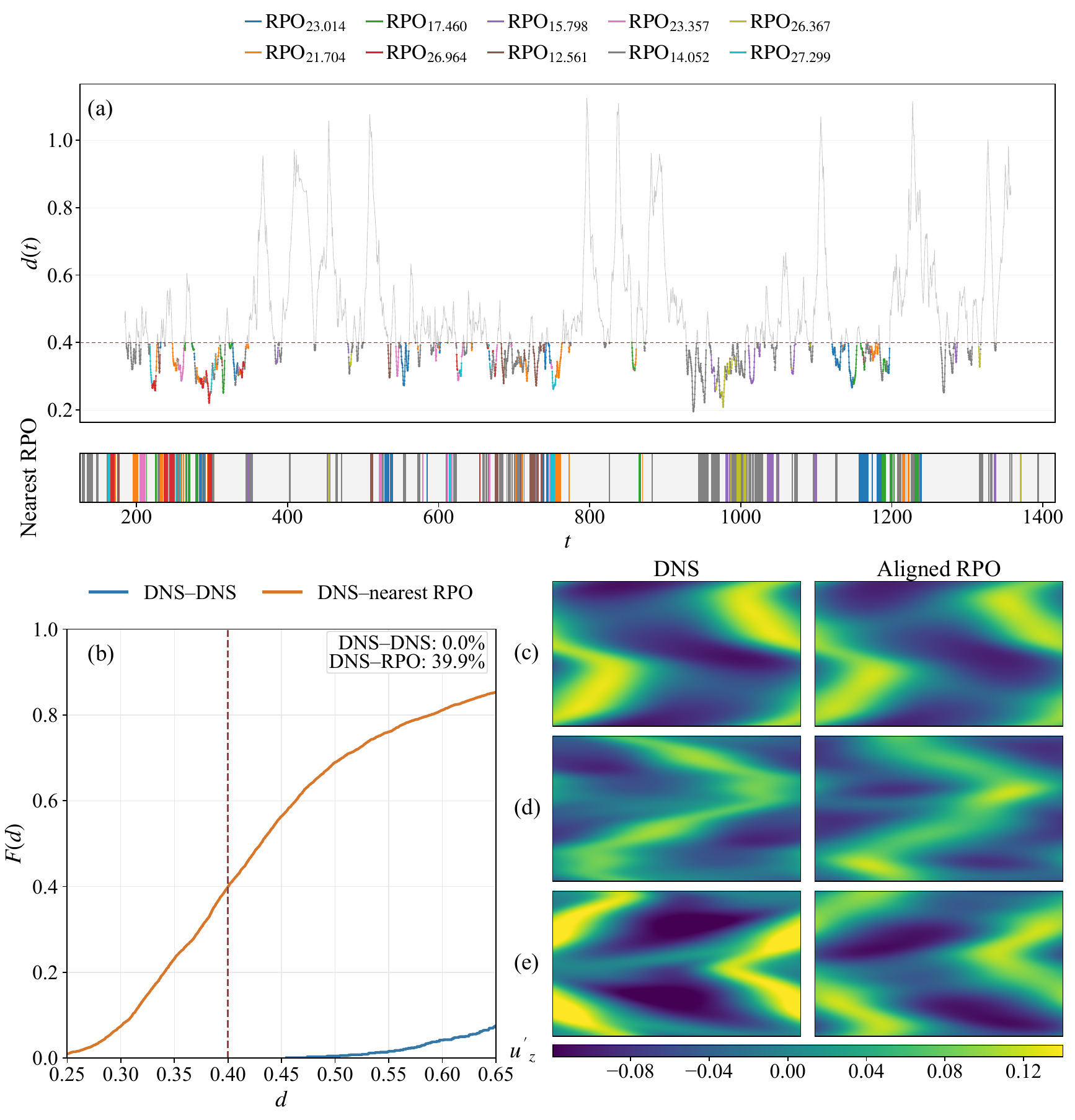}
\caption{
State-space proximity of the turbulent trajectory to the RPO library.
(a) Minimum normalized distance $d(t)$ between each DNS snapshot
and the RPO library.
The gray curve shows $d(t)$ along the complete turbulent trajectory,
while coloured segments denote intervals for which $d(t)\leq0.4$;
the colour identifies the nearest RPO.
(b) Empirical cumulative distributions of streamwise-aligned distances for 
DNS--DNS pairs and for 
DNS--nearest-RPO comparisons. 
(c--e) Representative aligned DNS--RPO states at $d\simeq0.2$, $0.4$, and $0.5$, respectively. Streamwise velocity fluctuations $u_z'$ in the
$z$--$\theta$ plane at $r/R\approx0.285$ for DNS (left) and  RPO (right)
}
\label{fig2}
\end{figure}

Supplemental Figure~\ref{fig2}  shows DNS snapshots and their nearest RPOs at distances $d\simeq0.2$, $0.4$, and $0.5$. While the dominant flow structures are well captured at $d\lesssim0.4$, appreciable discrepancies emerge at larger distances. The choice of $d=0.4$ is further supported by the cumulative distance distributions: $39.9\%$ of the DNS snapshots lie within this threshold of an RPO, whereas none of the sampled DNS–DNS pairs do.

We acknowledge  that we also tested a template-based reduction of the continuous streamwise translation symmetry using the method of slices. In this formulation, the streamwise phase is fixed relative to a template state. As discussed by \citet{budanur_jfm_2017}, however, a fixed-template slice is only locally valid. When the symmetry-reduced trajectory approaches the slice border, the group tangent of the state becomes nearly orthogonal to that of the template, making the reconstruction equation ill-conditioned and producing rapid changes, or discontinuities, in the inferred streamwise shift. We observed this behaviour for the present turbulent trajectories, which made the resulting symmetry-reduced coordinates unsuitable for robust DNS--RPO proximity measurements. We therefore do not use this fixed-template reduction for DNS--RPO distance calculations.
Instead, the continuous streamwise symmetry is treated pairwise by minimizing the full-state DNS--RPO distance over all streamwise translations. This directly computes the minimum distance between the corresponding group orbits in the original energy norm and avoids the template dependence and slice-border singularities associated with a
fixed-template construction.

\subsection*{Shadowing criteria}

\begin{figure}
\centering
\includegraphics[width=\linewidth]{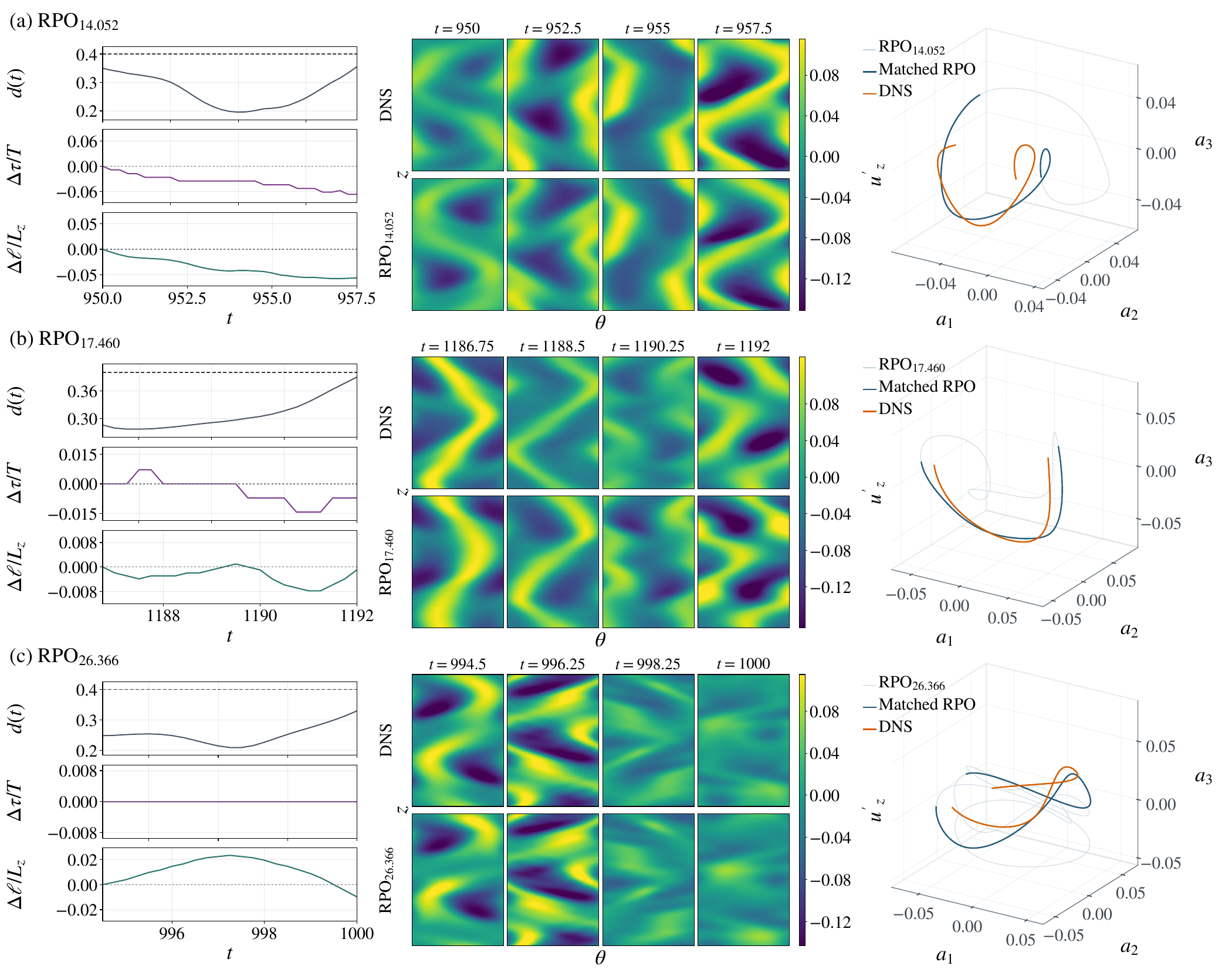} 
\caption{
 Representative shadowing events of the turbulent trajectory
with (a) $\mathrm{RPO}_{14.052}$, (b) $\mathrm{RPO}_{17.460}$, and (c) $\mathrm{RPO}_{26.367}$. Left: temporal evolution of the normalized state-space distance $d(t)$, temporal-phase mismatch $\Delta\tau/T$, and axial-shift variation $\Delta\ell/L$. Middle: instantaneous streamwise velocity fluctuations $u_z'$ in the $z$--$\theta$ plane at $r/R\approx0.285$ for DNS (top) and the phase- and symmetry-matched RPO (bottom).
Right: projections onto the first three principal components, showing the complete RPO (gray), the matched RPO segment (blue), and the turbulent trajectory (orange) over the shadowing interval. 
}
\label{fig:tracking}
\end{figure}

A turbulent trajectory is considered to shadow the $k$th RPO over a time interval $\mathcal{I}(t)$ if the following three conditions are satisfied.

First, the same RPO must remain the nearest member of the
library throughout the interval, with the distance satisfying
$d_k(t')\leq 0.4$ at every DNS snapshot
$t'\in\mathcal{I}(t)$.

Second, the turbulent trajectory must follow the temporal
evolution of the RPO. To assess this, we unwrap the optimal
temporal phase $\tau_k^*(t')$ across successive periods by
adding integer multiples of $T_k$. We denote the unwrapped
phase by $\widetilde{\tau}_k^*(t')$ and quantify its departure
from a linear evolution with unit slope using the coefficient
of determination
\begin{equation}
R_{\mathrm{loc}}^2
=
1-
\frac{
\sum_{t'\in\mathcal{I}(t)}
[\widetilde{\tau}_k^*(t')-(b_1+t')]^2
}{
\sum_{t'\in\mathcal{I}(t)}
[\widetilde{\tau}_k^*(t')
-\overline{\widetilde{\tau}_k^*}]^2
},
\end{equation}
where $b_1$ is the fitted intercept and
$\overline{\widetilde{\tau}_k^*}$ is the mean unwrapped phase over $\mathcal{I}(t)$. We require
$R_{\mathrm{loc}}^2\geq0.95$.

Third, shadowing must persist over a dynamically meaningful
time interval. We therefore require
\begin{equation}
T_{\mathcal{I}}\geq t_{\mathrm{esc},k},
\end{equation}
where $T_{\mathcal{I}}$ is the duration of the interval and
$t_{\mathrm{esc},k}$ is the characteristic escape time of
the $k$th RPO, defined in Section~3.

To quantify departures from the temporal evolution of the
RPO during a shadowing event, we define the phase mismatch
\begin{equation}
\Delta\tau_k(t)
=
\widetilde{\tau}_k^*(t)
-
\widetilde{\tau}_k^*(t_0)
-
(t-t_0),
\end{equation}
where $t_0$ denotes the beginning of the shadowing interval.
Similarly, the axial-shift mismatch is defined as
\begin{equation}
\Delta\ell_k(t)
=
\widetilde{\ell}_k^*(t)
-
\widetilde{\ell}_k^*(t_0),
\end{equation}
where $\widetilde{\ell}_k^*(t)$ denotes the unwrapped
optimal streamwise translation.

Supplemental Figure~\ref{fig:tracking} shows three representative shadowing events. In each case, the DNS trajectory remains close to
the corresponding RPO with small temporal and spatial mismatches. In particular, the temporal phase mismatch is negligible in panels (b,c). The evolution of the streamwise
velocity fluctuations and the corresponding PCA projections show that the agreement extends beyond instantaneous flow structures to their temporal evolution.

\section*{\textbf{SECTION 5}}

We investigate whether the statistical properties of turbulence can be reconstructed from orbit averages weighted according to the frequency with which the turbulent trajectory visits different regions of state space. 
To account for the relative frequency with which the turbulent trajectory visits different RPOs, we construct a Markov model
by assigning each DNS snapshot to its nearest RPO,
$j_n=\arg\min_j d_j(t_n)$. 
The transition probabilities
\begin{equation}
P_{ij}=\frac{N_{ij}}{\sum_k N_{ik}},
\end{equation}
are obtained by counting transitions from RPO$_i$ to RPO$_j$
between successive DNS snapshots ($\Delta t=0.25$).
The statistical weights are then given by the stationary
distribution of $\mathbf{P}$,
\begin{equation}
\boldsymbol{w}^{\mathrm{P}\,T}\mathbf{P}
=\boldsymbol{w}^{\mathrm{P}\,T},
\qquad \sum_j w_j^{\mathrm{P}}=1.
\end{equation}

For a sufficiently long stationary trajectory, the stationary distribution of the empirical transition matrix approaches the occupation frequencies of the nearest-RPO sequence. Consequently, the weights used here quantify the relative frequency with which different RPOs are assigned to the turbulent trajectory.

\begin{figure}
\centering
\includegraphics[width=\textwidth]{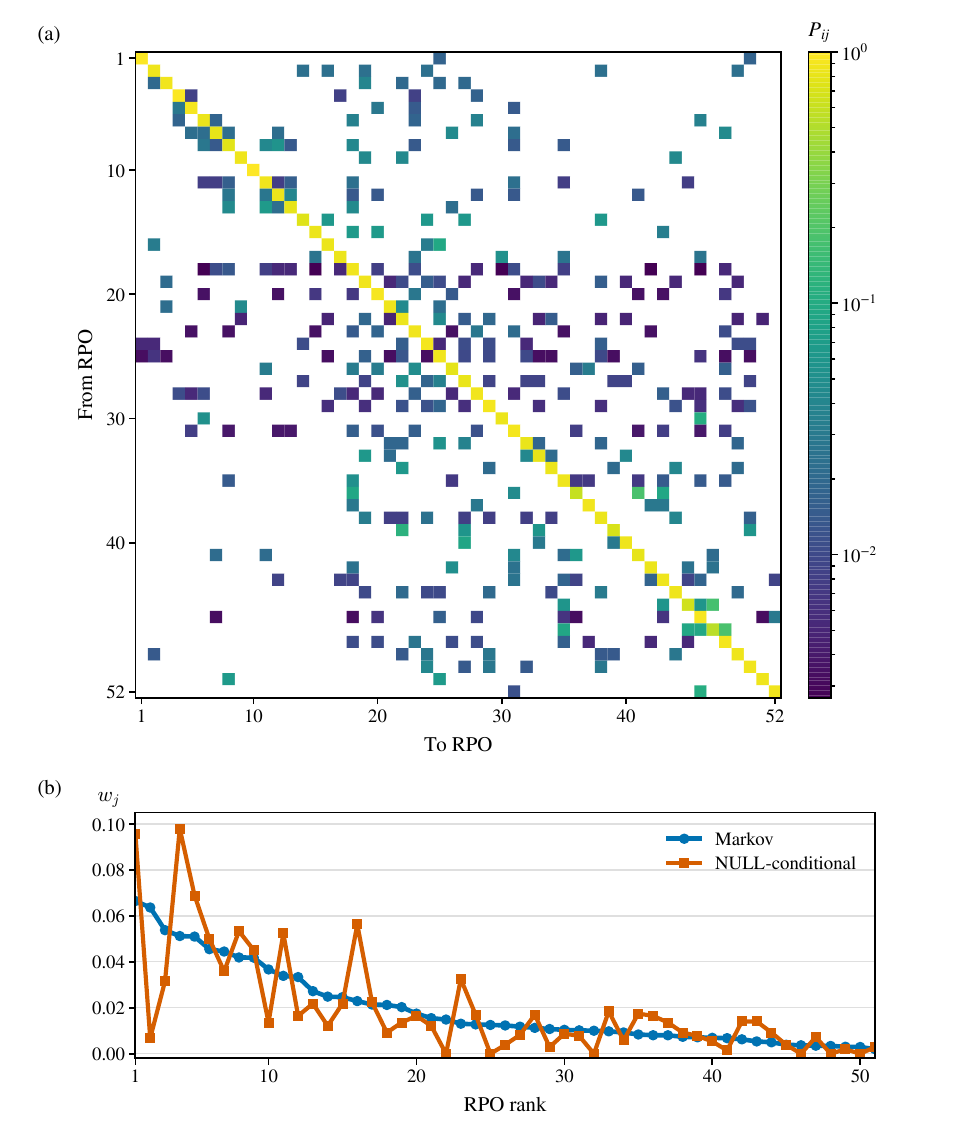}
\caption{
Dynamically inferred statistical weights of the RPOs. RPOs are ranked by decreasing Markov weight.
(\textit{a}) Empirical transition matrix constructed from the
nearest-RPO sequence of the DNS trajectory.
(\textit{b}) Corresponding stationary weights
$w_j^{\mathrm{P}}$, compared with the NULL-conditional weights.
}
\label{fig:markov_network}
\end{figure}

Supplemental Figure~\ref{fig:markov_network}a shows the transition matrix.     The dominance of the diagonal entries indicates that successive turbulent snapshots frequently retain the same nearest-RPO assignment. The corresponding stationary weights
(Supplemental Figure~\ref{fig:markov_network}b) vary considerably across the RPO library, indicating that some RPOs are visited more frequently than others.

The preceding construction assigns each DNS snapshot to its nearest RPO regardless of their separation in state space.
To account for the incomplete coverage of the turbulent attractor, we introduce an additional NULL state,
\begin{equation}
s(t)=
\begin{cases}
\arg\min_j d_j(t), & d(t)\leq 0.4,\\
\mathrm{NULL}, & d(t)>0.4.
\end{cases}
\label{eq:null_state}
\end{equation}

Conditioning the stationary distribution $\boldsymbol{\pi}$ of the augmented Markov chain on occupation of an RPO state
yields the weights
\begin{equation}
w_j^{\mathrm{N}}=\frac{\pi_j}{1-\pi_{\mathrm{NULL}}}.
\label{eq:null_weights}
\end{equation}
The NULL-conditional weights describe the relative occupation of the RPO states given that the turbulent trajectory lies within the prescribed distance threshold. They do not account for the contribution of the NULL state to the unconditional turbulent statistics.

\begin{figure}[t]
\centering
\includegraphics[width=\linewidth]{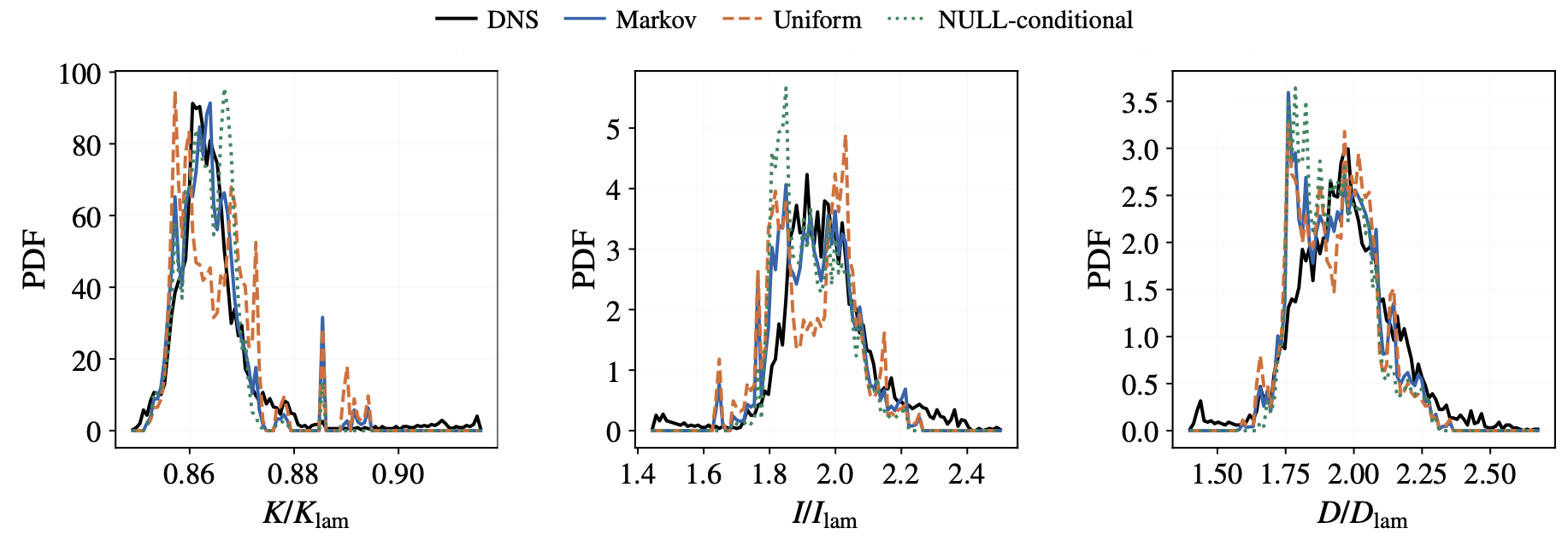}
\caption{
PDFs of kinetic energy $K/K_{lam}$, power input $I/I_{lam}$, and dissipation $D/D_{lam}$.
}
\label{fig:PDF}
\end{figure}

Supplemental Figure~\ref{fig:PDF} compares the probability density functions of the kinetic energy, power input, and dissipation obtained from DNS and the RPO reconstruction.

\section*{\textbf{SECTION 6}}

In this section, we present the mean momentum balance.
Averaging the axial momentum equation over the periodic
directions and time (one period for each RPO) yields
\begin{equation}
0=\frac{32\overline{\mathcal I}}{Re}
+\frac{1}{r}\frac{d}{dr}
\left[
r\left(
\frac{1}{Re}\frac{dU_z}{dr}-R_{rz}
\right)
\right],
\end{equation}
where $U_z=\langle u_z\rangle$ and
$R_{rz}=\langle u_r'u_z'\rangle$.
Here, $\langle u_r\rangle=0$ follows from incompressibility
and regularity at the pipe axis.
Integrating radially and imposing regularity at $r=0$
and no slip at $r=1/2$ gives
\begin{equation}
U_z(r)=2\overline{\mathcal I}(1-4r^2)
-Re\int_r^{1/2}R_{rz}(s)\,ds.
\end{equation}
The constant mass-flux constraint,
$8\int_0^{1/2}rU_z(r)\,dr=1$, then relates the mean energy
input and wall shear stress to the Reynolds shear stress,
\begin{equation}
\overline{\mathcal I}
=1+4Re\int_0^{1/2}r^2R_{rz}(r)\,dr,
\qquad
\tau_w=\frac{8\overline{\mathcal I}}{Re}.
\end{equation}

\begin{figure}[t]
\centering
\includegraphics[width=\linewidth]{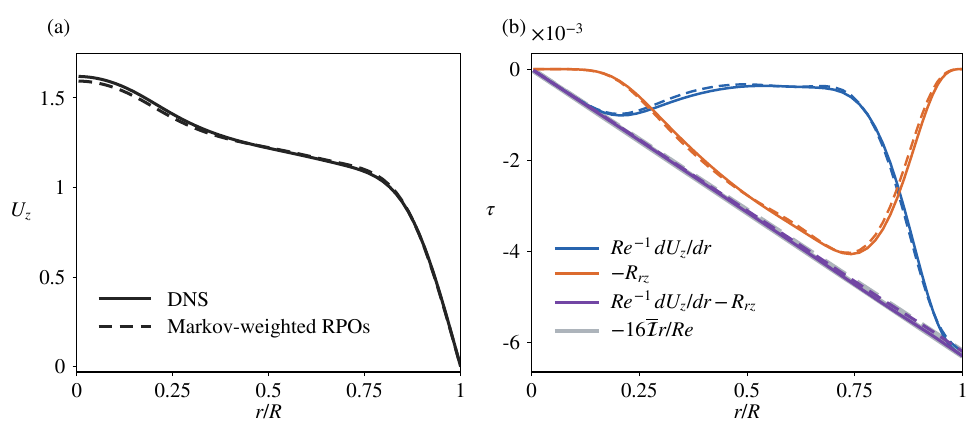}
\caption{
(a) Mean axial velocity profiles for DNS and Markov-weighted RPOs.
(b) Viscous stress $Re^{-1}dU_z/dr$, Reynolds stress contribution $-R_{rz}$, their sum, and the theoretical balance $-16\overline{\mathcal I}r/Re$.
Solid and dashed lines represent DNS and Markov-weighted RPOs, respectively.
}
\label{fig:si_mean_momentum}
\end{figure}

Since the momentum balance is linear in the averaged quantities, it also holds for the weighted RPO statistics, with $R_{rz}^{\mathrm{RPO}}=\sum_k w_kR_{rz,k}$. Supplemental Figure~\ref{fig:si_mean_momentum}a compares the  velocity profiles for DNS and the Markov-weighted  case. The
relative error
is $0.876\%$ for the directly weighted profile and $0.913\%$ for the momentum-reconstructed profile. The maximum absolute deviations are $1.59\%$ and $1.66\%$ of the peak DNS velocity, respectively.
Supplemental Figure~\ref{fig:si_mean_momentum}b further shows that the total shear stress for both DNS and the weighted RPO ensemble follows the linear radial dependence predicted by the mean momentum balance.

%

\end{document}